\documentclass[%
 reprint,
 longbibliography,
superscriptaddress,
 amsmath,amssymb,
 aps,
pra,
]{revtex4-2}

\usepackage{braket}
\usepackage{graphicx}
\usepackage{bm}
\usepackage{hyperref}
\usepackage{multirow}
\usepackage{placeins}
\hypersetup{colorlinks=true, citecolor=blue, urlcolor=blue, linkcolor=blue}
\begin{document}

\title{A Chip-Based Quantum Access Network with Composable Security}

\author{Yiming Bian}
\thanks{These two authors contributed equally to this work}
 \affiliation{%
 State Key Laboratory of Information Photonics and Optical Communications, School of Electronic Engineering, Beijing University of Posts and Telecommunications, Beijing, 100876, China
}%
 \affiliation{%
 Department of Computer Science, University of York, York YO10 5GH, UK
}%

\author{Yan Pan}
\thanks{These two authors contributed equally to this work}
 \affiliation{%
 National Key Laboratory of Security Communication, Institute of Southwestern Communication, Chengdu 610041, China
}%

\author{Xuesong Xu}
 \affiliation{%
 State Key Laboratory of Information Photonics and Optical Communications, School of Electronic Engineering, Beijing University of Posts and Telecommunications, Beijing, 100876, China
}%

\author{Jiale Mi}
 \affiliation{%
 State Key Laboratory of Information Photonics and Optical Communications, School of Electronic Engineering, Beijing University of Posts and Telecommunications, Beijing, 100876, China
}%

\author{Dan Li}
 \affiliation{%
 State Key Laboratory of Information Photonics and Optical Communications, School of Electronic Engineering, Beijing University of Posts and Telecommunications, Beijing, 100876, China
}%

\author{Jie Yang}
 \affiliation{%
 State Key Laboratory of Information Photonics and Optical Communications, School of Electronic Engineering, Beijing University of Posts and Telecommunications, Beijing, 100876, China
}%
 \affiliation{%
 National Key Laboratory of Security Communication, Institute of Southwestern Communication, Chengdu 610041, China
}%

\author{Heng Wang}
 \affiliation{%
 National Key Laboratory of Security Communication, Institute of Southwestern Communication, Chengdu 610041, China
}%

\author{Yang Li}
 \affiliation{%
 National Key Laboratory of Security Communication, Institute of Southwestern Communication, Chengdu 610041, China
}%

\author{Wei Huang}
 \affiliation{%
 National Key Laboratory of Security Communication, Institute of Southwestern Communication, Chengdu 610041, China
}%

\author{Song Yu}%
 \affiliation{%
 State Key Laboratory of Information Photonics and Optical Communications, School of Electronic Engineering, Beijing University of Posts and Telecommunications, Beijing, 100876, China
}%

\author{Stefano Pirandola}%
 \email{stefano.pirandola@york.ac.uk}
 \affiliation{%
 Department of Computer Science, University of York, York YO10 5GH, UK
}%

\author{Bingjie Xu}
 \email{xbjpku@163.com}
 \affiliation{%
 National Key Laboratory of Security Communication, Institute of Southwestern Communication, Chengdu 610041, China
}%

\author{Yichen Zhang}%
 \email{zhangyc@bupt.edu.cn}
 \affiliation{%
 State Key Laboratory of Information Photonics and Optical Communications, School of Electronic Engineering, Beijing University of Posts and Telecommunications, Beijing, 100876, China
}%
\affiliation{%
Beijing Key Laboratory of Optical Quantum Information Network, Beijing University of Posts and Telecommunications, Beijing 100876, China
}%

\date{\today}
\begin{abstract}
Quantum access networks offer a scalable and cost-effective paradigm for broad-scale quantum cryptography by sharing central server infrastructure across multiple end users. In particular, continuous-variable solutions stand out due to their capacity for simultaneous, independent key generation among users without requiring complex time or wavelength multiplexing schemes.
However, practical deployment requires both composable key generation accounting for experimental imperfections and silicon-photonic user receivers for compact, cost-effective implementation, neither of which has yet been demonstrated in Gaussian-modulated point-to-multipoint quantum access networks.
Here, we bridge these gaps by introducing a multi-user composable security framework and demonstrating a coherent-state quantum access network compatible with photonic integration. Utilizing a four-node experimental platform with a chip-based receiver, we show simultaneous, independent composable key generation between a central server and three end users. At a block length of $5.12\times10^9$ symbols, the network achieves a total composable key rate of 39.53 Mbps, and promises a total rate of 11.31 Mbps when all three users adopt silicon-photonic receivers under equivalent channel conditions. 
These results establish photonic integration as a practical route to simultaneous multi-user quantum key distribution with composable security. By combining shared server infrastructure with integrated user receivers, this approach reduces terminal hardware requirements while providing composable security guarantees, paving the way for scalable quantum-secure connectivity at the network edge.
\end{abstract}

\maketitle

Quantum key distribution (QKD) leverages the principles of quantum mechanics to facilitate the establishment of a provably secure, shared random cryptographic key between two parties \cite{bennet1984quantum, AdvInQC, PTPQKDRMV2020,Usenko2026CVCommunication}. In moving towards large-scale deployment \cite{QCnetVienna2009, QCNetToyoko, CambridgeQN, HuweiQN, QCnetNature2021}, providing QKD network access to a massive end-user base remains a critical challenge, often referred to as the ``last-mile'' problem in quantum communications. To address this problem, quantum access network (QAN) is proposed as a scalable and resource-efficient solution \cite{townsend1997quantum, frohlich2013quantum}. The core principle of QAN is to multiplex high-cost network resources at a central server node among multiple user nodes, thereby eliminating the need to deploy full, dedicated QKD systems for every individual server-user link. Continuous-variable (CV) QKD, utilizing coherent state preparation and coherent detection, emerges as a particularly suitable technique for QANs. It offers high secret key rates over short distances \cite{TheorPLOB2017,CVMDIYork,SubGbps,hajomer2024continuous}, robust co-propagation performance with classical signals \cite{eriksson2019wavelength,hajomer2025coexistence}, and compatibility with standard telecommunication infrastructure \cite{zhang2019continuous,CvExp202kmPRL,hajomer2024long}. Furthermore, coherent detection enables the use of integrated photonic detectors that are highly suitable for scalable deployment \cite{CvExpSOICVQKD2019,hajomer2024continuous,bian2024continuous,pietri2024experimental}.

From the perspective of security proofs, CV-QAN solutions are generally categorized into two paradigms: degenerated point-to-point schemes \cite{huang2021realizing,liu2024integrated,xu2025ofdm} and networked multi-user schemes \cite{hajomer2024continuous2,pan2025high,bian2026approaching}. The former leverages established one-way CV-QKD security proofs by analyzing each server-user link individually. It benefits from a mature CV-QKD protocol family, supporting both Gaussian \cite{xu2025ofdm} and discrete \cite{liu2024integrated} modulation formats, and providing asymptotic and finite-size key rates \cite{xu2025ofdm}. However, reducing a multi-party network to a series of bipartite systems inherently limits the performance. To achieve high key rates and simultaneous generation, such schemes rely heavily on frequency division multiplexing \cite{liu2024integrated,xu2025ofdm}. This necessitates the server devices with large bandwidths and increases the complexity of the network. In contrast, networked multi-user schemes enable concurrent, independent key generation by inherently integrating user decoupling into the security framework \cite{hajomer2024continuous2,pan2025high,bian2026approaching}. Despite offering superior concurrency and performance, the complexity of analyzing a multi-party system currently restricts the security proof. The resulting key rates lack composability, limiting their integration into broader cryptographic infrastructures.

\begin{figure*}
    \centering
    \includegraphics[width=15.5 cm]{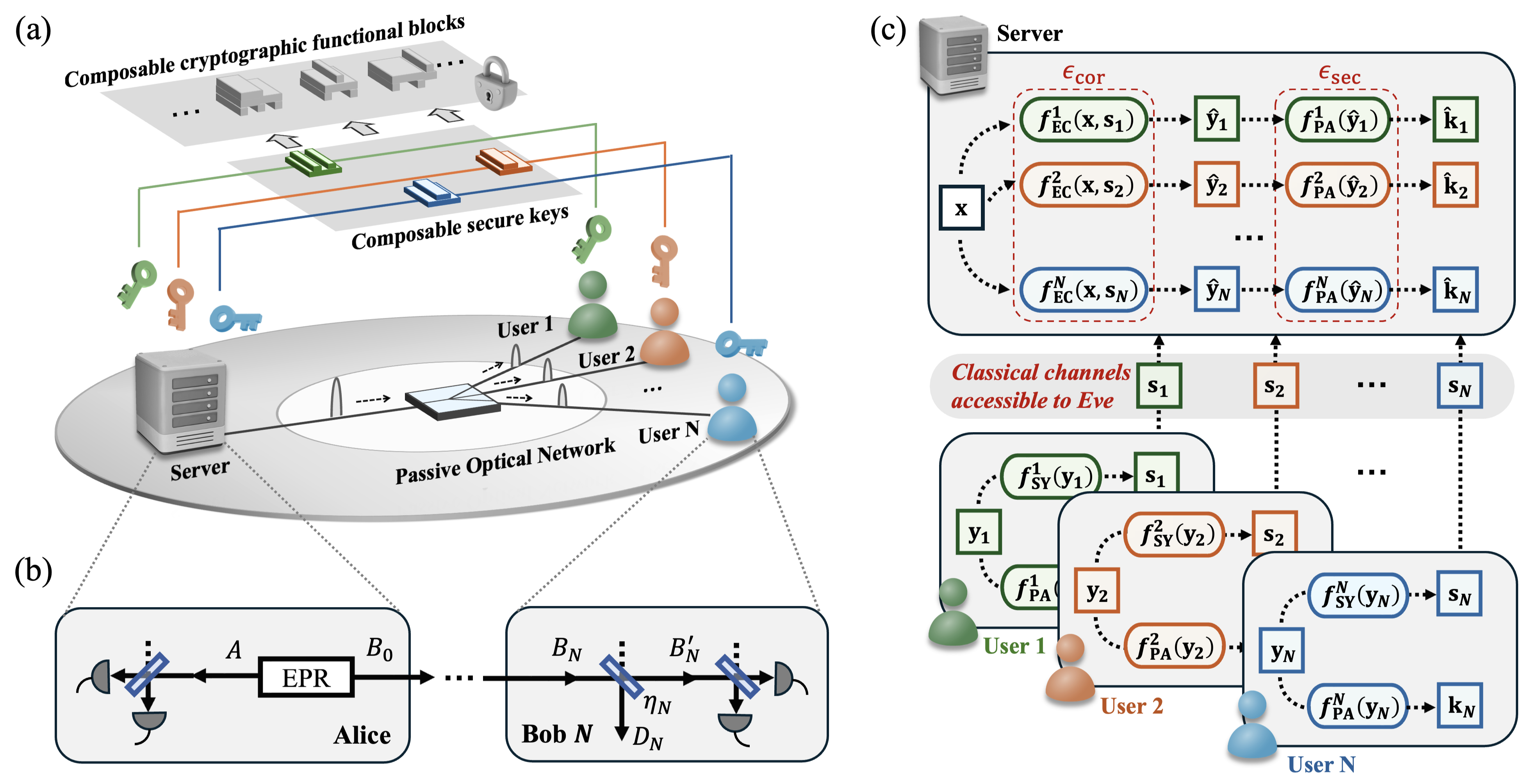}
    \caption{\textbf{Point-to-multipoint CV-QAN protocol with composable security.} (a) Simultaneous composable key generation in CV-QAN, where independent keys are generated between the server and individual users for integration with other cryptographic functional blocks. (b) Entanglement-based scheme for Server (Alice) and User $N$ (Bob $N$). (c) Reconciliation and privacy amplification between the server and users. $\epsilon_\text{cor}$ and $\epsilon_\text{sec}$ are the composable security coefficients regarding correctness and secrecy. $\mathbf{x}$ and $\mathbf{y}_i$ are the discretized results, and $\mathbf{s}_i$ is User $i$'s syndrome. All users' syndromes are publicly transmitted through a classical channel accessible to Eve. $f_{\mathrm{EC}}^{i}(\mathbf{x}, \mathbf{s}_i)$: error correction assisted by syndrome $\mathbf{s}_i$ from Bob $i$, $f_{\mathrm{PA}}^{i}$: privacy amplification between Alice and Bob $i$, $f_{\mathrm{SY}}^{i}$: Bob $i$'s syndrome calculation.}\label{Fig: Protocol}
\end{figure*}

From a practical perspective, although coherent detection is compatible with photonic integration, the networked multi-user demonstrations discussed above still rely on discrete-component receivers. Since each user requires a dedicated receiver, the associated hardware footprint and complexity become increasingly burdensome as the network expands, despite the sharing of central server resources. User-side photonic integration is therefore essential to translating the resource-sharing advantages of CV-QANs into scalable deployment. Together, these theoretical and practical challenges motivate a network architecture that combines simultaneous, composably secure key generation with compact, integrated receivers.

In this article, we propose and experimentally demonstrate a high-rate, photonically integrable CV-QAN with composable security. The protocol enables simultaneous, end-to-end composable key generation between a central server and multiple end users. Reducing the multimode residual statistics to conditional two-mode covariance matrices offers a finite-size characterization, while tensor-product reduction tightens the composable key-rate bound. For low-cost, scalable deployment, heterodyne detection facilitates user-side photonic integration, while reverse reconciliation centralizes heavy error-correction decoding at the server. We implement the protocol in a 1-GBaud, four-node network comprising a central server and three users, including one with an integrated silicon-photonic receiver. At a block length of $5.12\times10^{9}$ symbols, per-user composable key rates of 20.31, 16.36, and 2.86~Mbps are obtained, corresponding to a total rate of 39.53~Mbps. Under equivalent channel conditions, we numerically obtain a projected total composable key rate of 11.31 Mbps when all three users adopt silicon-photonic receivers, and confirm positive composable key rates for up to eight chip-based users. These results demonstrate that composable security, concurrent key generation, and photonic integration can be combined in a high-speed CV-QAN, providing a practical foundation for next-generation secure communication infrastructures with compatibility, cost efficiency, and high performance.

~\\
\textbf{Results}
~\\
\textbf{Composable quantum access network protocol}

\noindent 
Composable security quantifies the deviation of a real cryptographic protocol from an ideal resource by a parameter $\epsilon$, with composition allowing the parameters of constituent subroutines to be added into an overall security bound \cite{portmann2022security}. This property is particularly important for the CV-QAN illustrated in Fig.~\ref{Fig: Protocol}(a), where a central server establishes a link-specific key with each of $N$ users over a passive optical network. The key generated on each link can be supplied to encryption, authentication, and other composably secure cryptographic modules while retaining an end-to-end composable security guarantee. Specifically, if key generation on link $i$ has security parameter $\epsilon_i^{\mathrm{key}}$ and the subsequent cryptographic modules have parameters $\{\epsilon_{i,k}^{\mathrm{mod}}\}_k$, we define the end-to-end security parameter of the complete application on that link as $\epsilon_i^{\mathrm{end}} := \epsilon_i^{\mathrm{key}} + \sum_k \epsilon_{i,k}^{\mathrm{mod}}$. Provided that each link key is secure jointly against Eve and all non-target users, the security parameters of the different links also compose additively, giving an overall network bound $\epsilon_{\mathrm{net}}=\sum_i\epsilon_i^{\mathrm{end}}$, thereby guaranteeing predictable overall network security.

For a network using Gaussian modulated coherent state source and heterodyne detections, Fig~\ref{Fig: Protocol}(b) presents the entanglement-based (EB) scheme. Alice prepares an EPR state and distributes its $B_0$ mode to $N$ Bobs, who independently perform heterodyne detection. Bob $i$'s detection efficiency is modelled by a beam splitter of transmittance $\eta_i$. This EB scheme is equivalent to a prepare-and-measure realization based on Gaussian-modulated coherent states and coherent detection \cite{GaussianQuantumInformation,GG02PRL}, enabling implementation with coherent optical hardware. Independent keys are generated by reverse reconciliation and privacy amplification, as shown in Fig.~\ref{Fig: Protocol}(c). Each user computes a syndrome $\textbf{s}_i$ and sends it to the server over a classical channel accessible to Eve. The server then uses the syndrome to reconcile its modulation data $\textbf{x}$ with the corresponding user output $\textbf{y}_i$. The correctness parameter $\epsilon_{\mathrm{cor}}$ bounds the probability that verification passes while $\hat{\textbf{y}}_i \neq \textbf{y}_i$. Independent privacy amplification subsequently decouples each user's key jointly from Eve and all other users. The secrecy parameter $\epsilon_{\mathrm{sec}}$ bounds the trace distance between the resulting key and an ideal uniform key. Thus, each link is $\epsilon$-secure with $\epsilon = \epsilon_{\mathrm{cor}} + \epsilon_{\mathrm{sec}}$, and equal per-link security budgets give an overall network parameter of $N\epsilon$.

~\\
\textbf{Composable key rate}

\noindent 
A central challenge in establishing composable security for a multi-user network is to incorporate the information held by Eve and all non-target users into a composable key-rate bound.
For a target link $A\text{--}B_i$, privacy amplification must decouple Bob $i$'s key jointly from Eve and all non-target users, denoted by $\mathbf{B}_{-i}$. Although successful error correction generally destroys the tensor-product structure of the post-reconciliation state $\sigma_i^n$, tensor-product reduction bounds its $\epsilon_{\mathrm{s}}$-smooth min-entropy by that of the pre-error-correction state \cite{PirandolaPapanastasiou2024},
\begin{equation}
    H_{\min}^{\epsilon_{\mathrm{s}}}
    \left(
        B_i^n \middle| E^n\mathbf{B}_{-i}^n
    \right)_{\sigma_i^n}
    \geq
    H_{\min}^{\epsilon_{\mathrm{s}}}
    \left(
        B_i^n \middle| E^n\mathbf{B}_{-i}^n
    \right)_{\rho_{B_i\mathbf{B}_{-i}E}^{\otimes n}} .
    \label{Eq: tensorProductReduction}
\end{equation}
In the present protocol, heterodyne measurements map the non-target users' quantum modes to classical outcome registers, denoted by $\mathbf{Y}_{-i}$.
Applying the asymptotic equipartition property to the product state on the right and including reconciliation leakage, hashing, and correctness gives the composable key rate per transmitted signal \cite{PirandolaPapanastasiou2024} (see Secs.~S1--S4 of the Supplementary Information for the derivation),
\begin{equation}
    R_{\mathrm{LB}}^{AB_i}
    =
    p_{\mathrm{ec}}^i
    \frac{
        nR_{\mathrm{wc}}^{AB_i}
        -
        \sqrt{n}\Delta_{\mathrm{aep}}
        +
        \log_2
        \left(
            \epsilon_{\mathrm{h}}^2\epsilon_{\mathrm{cor}}
        \right)
    }{n'} ,
    \label{Eq: composableRate}
\end{equation}
where $p_{\mathrm{ec}}^i$ is the error-correction success probability, $n$ is the number of signals entering the entropy bound, $n'$ is the total block length, $\Delta_{\mathrm{aep}}$ is the scaling penalty, and $\epsilon_{\mathrm{h}}=\epsilon_{\mathrm{sec}}-\epsilon_{\mathrm{s}}$. The worst-case key rate under finite-size effect is
\begin{equation}
    R_{\mathrm{wc}}^{AB_i}
    =
    \beta I(X:Y_i)
    -
    I(Y_i:\mathbf{Y}_{-i})
    -
    \chi_{\mathrm{wc}}(Y_i:E|\mathbf{Y}_{-i}) .
    \label{Eq: Rwc}
\end{equation}
Here, $\beta$ is the reconciliation efficiency, $X$ and $Y_i$ are Alice's and Bob $i$'s heterodyne outcomes, and $\mathbf{Y}_{-i}\equiv\{Y_j:j\neq i\}$ collects those of all non-target Bobs. The measured mutual-information terms account for the reconciled Alice--Bob correlation and the non-target users' side information, while the finite-size analysis below maximizes Eve's conditional Holevo information. The evaluation of these information quantities, including trusted detection, is detailed in Sec.~S5 of the Supplementary Information.

\begin{figure}
    \centering
    \includegraphics[width=\columnwidth]{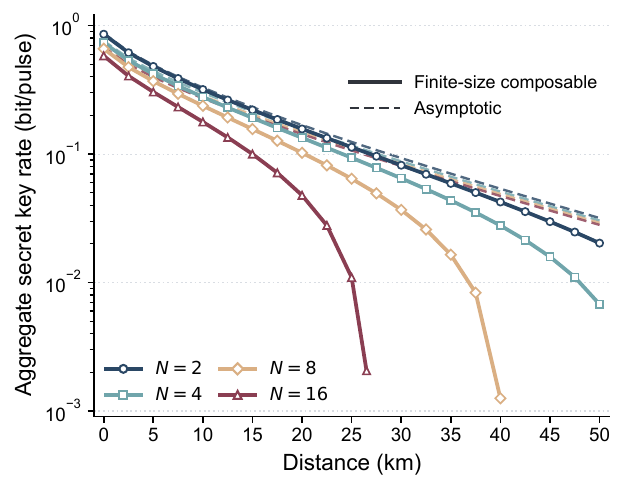}
    \caption{\textbf{Finite-size total key rates with ideal detection.} Total secret key rate versus distance (in km) for $N=2$, 4, 8, and 16 users. Solid curves show the composable rates under finite-size analysis, while dashed curves show the corresponding asymptotic rates. The total block length is $n'=7.5\times10^{9}$ symbols, comparable to that used in experimental CV-QKD with composable security \cite{CVNC2022}.}
    \label{Fig: IdealDetectorAggregate}
\end{figure}

\begin{figure*}
    \centering
    \includegraphics[width=\textwidth]{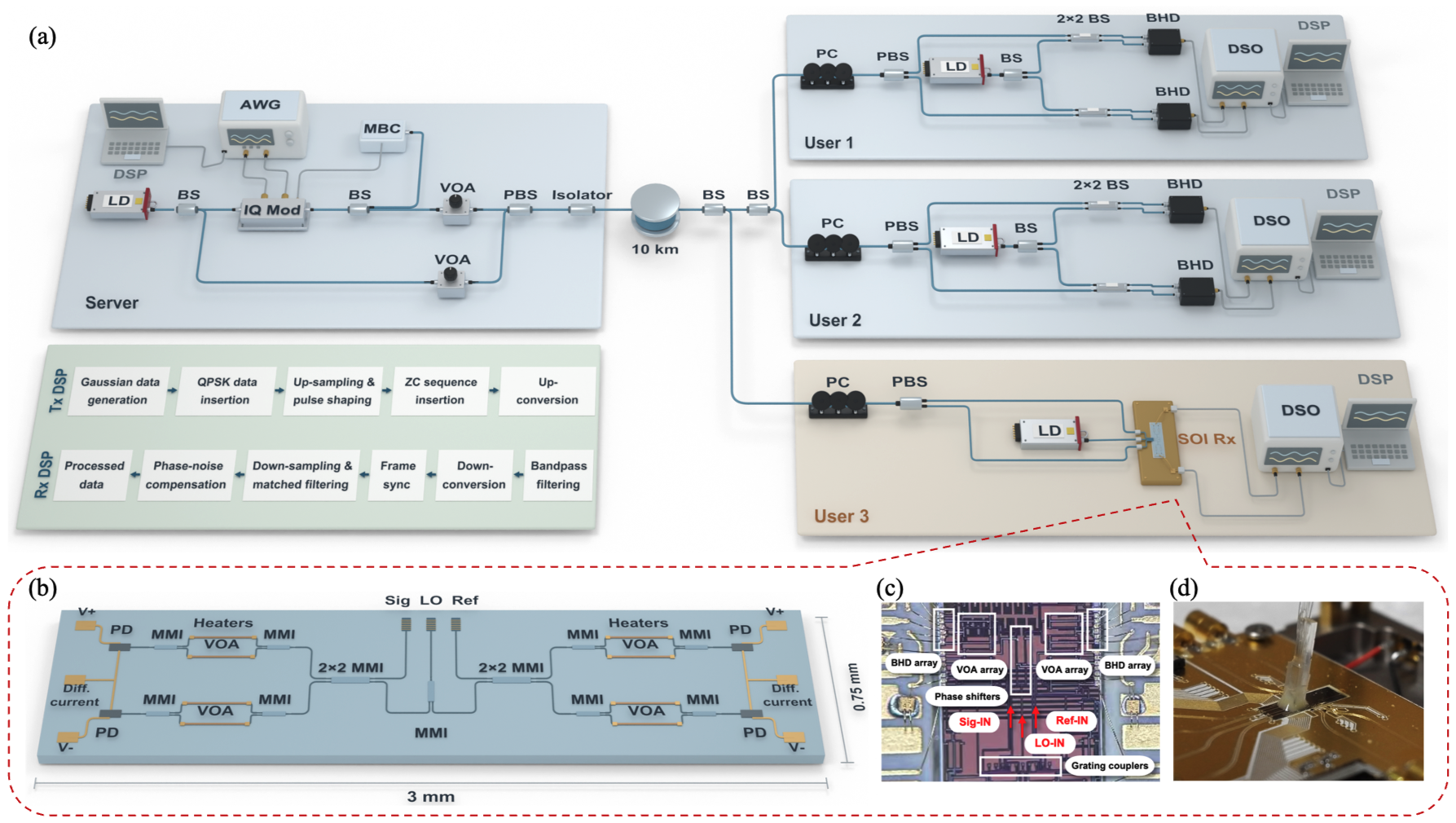}
    \caption{\textbf{Experimental four-node CV-QAN and chip-based receiver.}
(a) Network architecture comprising one server, a 10-km feeder fiber, a passive optical distribution network, and three users, together with the transmitter and receiver digital-signal-processing (DSP) routines. Users 1 and 2 employ discrete-component coherent receivers, whereas User 3 employs a silicon-photonic receiver.
(b) Layout of the $3\times0.75~\mathrm{mm}^{2}$ silicon-photonic receiver, including the balanced photodetector and optical-control modules.
(c) Microscope image of the fabricated chip.
(d) Photograph of the packaged chip.}
\label{Fig: Exp}
\end{figure*}

\par\medskip
\noindent\textbf{Conditional two-mode finite-size analysis}
\par\nobreak\smallskip
\noindent
For finite-size parameter estimation under collective Gaussian attacks \cite{CVSecure2006second,CVSecure2006}, the number of independent parameters in the global multimode covariance matrix grows quadratically with the number of users. We instead condition each target link on the non-target users' heterodyne outcomes. Partitioning the measured covariance matrix into the target two-mode subsystem $AB_i$ and the joint $(N-1)$-mode subsystem $\mathbf{B}_{-i}$, and denoting their estimated $2(N-1)\times4$ cross-covariance block by $\widehat{\Sigma}_i$, gives the conditional two-mode estimator \cite{GaussianQuantumInformation},
\begin{equation}
    \widehat{\gamma}_{AB_i}^{\,\mathbf{Y}_{-i}} = \widehat{\gamma}_{AB_i} - \widehat{\Sigma}_i^{T} \left(\widehat{\gamma}_{\mathbf{B}_{-i}} + I_{2(N-1)}\right)^{-1} \widehat{\Sigma}_i .
    \label{Eq: conditionalCM}
\end{equation}
For jointly Gaussian heterodyne outcomes, the conditional covariance $\Sigma_{\mathrm{het},i}^{c}=(\gamma_{AB_i}^{\,\mathbf{Y}_{-i}}+I_4)/2$ equals the covariance of the residual $R_i$ in the linear regression $U=L_iZ+R_i$ \cite{Muirhead1982}, where $U=(X_x,X_p,Y_{i,x},Y_{i,p})^T$, $Z=\mathbf{Y}_{-i}$, $\Sigma_{UZ}:=\operatorname{Cov}(U,Z)$, and $\Sigma_Z:=\operatorname{Cov}(Z,Z)$. The regression coefficient is $L_i=\Sigma_{UZ}\Sigma_Z^{-1}$. For $n$ independent and identically distributed samples with known zero means, we estimate $L_i$ by least squares from the same data and define the fitted residuals as $\widehat r_{i,k}=U_k-\widehat L_iZ_k$. 

Collect the conditioning samples into the design matrix $\mathsf Z=(Z_1,\ldots,Z_n)^T\in\mathbb R^{n\times 2(N-1)}$. The residual scatter matrix is $S_{R,i}:=\sum_{k=1}^{n}\widehat r_{i,k}\widehat r_{i,k}^{T}=n\widehat{\Sigma}_{\mathrm{het},i}^{c}$, where the sample covariances are normalized by $1/n$. For $\operatorname{rank}\mathsf Z=2(N-1)$, the residual scatter matrix follows a Wishart distribution (see Sec.~S6 of the Supplementary Information for the derivation):
\begin{equation}
    S_{R,i}\mid\mathsf Z \sim W_4\left(\Sigma_{\mathrm{het},i}^{c},\nu\right), \qquad \nu=n-2(N-1).
    \label{Eq: residualWishart}
\end{equation}
Here, $W_4(\Sigma,\nu)$ denotes the four-dimensional Wishart distribution with scale matrix $\Sigma$ and $\nu$ degrees of freedom, such that $\mathbb{E}[S_{R,i}\mid\mathsf Z]=\nu\Sigma_{\mathrm{het},i}^{c}$.

For a per-link parameter-estimation failure probability $\epsilon_{\mathrm{pe},i}$, the Gaussian random-matrix singular-value bound of \cite{DavidsonSzarek2001} gives, with probability at least $1-\epsilon_{\mathrm{pe},i}$,
\begin{equation}
    S_{R,i}/b_{\nu,4}
    \preceq \Sigma_{\mathrm{het},i}^{c} \preceq S_{R,i}/a_{\nu,4}.
    \label{Eq: wishartRegion}
\end{equation}
Here, $a_{\nu,4}=(\sqrt{\nu}-2-t_i)^2$, $b_{\nu,4}=(\sqrt{\nu}+2+t_i)^2$, and $t_i=\sqrt{2\ln(2/\epsilon_{\mathrm{pe},i})}$, with $\sqrt{\nu}>2+t_i$. This Loewner-order interval preserves joint covariance fluctuations. Under the quadrature-symmetric model, the worst-case Holevo information is
\begin{equation}
    \chi_{\mathrm{wc}}(Y_i:E|\mathbf{Y}_{-i})
    = \max_{\gamma\in\mathcal{C}_i^{\epsilon_{\mathrm{pe},i}}}
      \chi(Y_i:E|\mathbf{Y}_{-i})_{\gamma}.
    \label{Eq: worstcaseHolevo}
\end{equation}
Here, $\mathcal{C}_i^{\epsilon_{\mathrm{pe},i}}$ is the set of physical covariance matrices $\gamma$ for which $(\gamma+I_4)/2$ satisfies Eq.~\eqref{Eq: wishartRegion} and $\gamma+i\Omega\succeq0$. 
Including parameter-estimation failure, the total security parameter for key generation on link $i$ is bounded by $\epsilon_i^{\mathrm{key}}:=\epsilon_{\mathrm{cor},i}+\epsilon_{\mathrm{sec},i}+\epsilon_{\mathrm{pe},i}$.

\begin{figure*}
    \centering
    \includegraphics[width=17 cm]{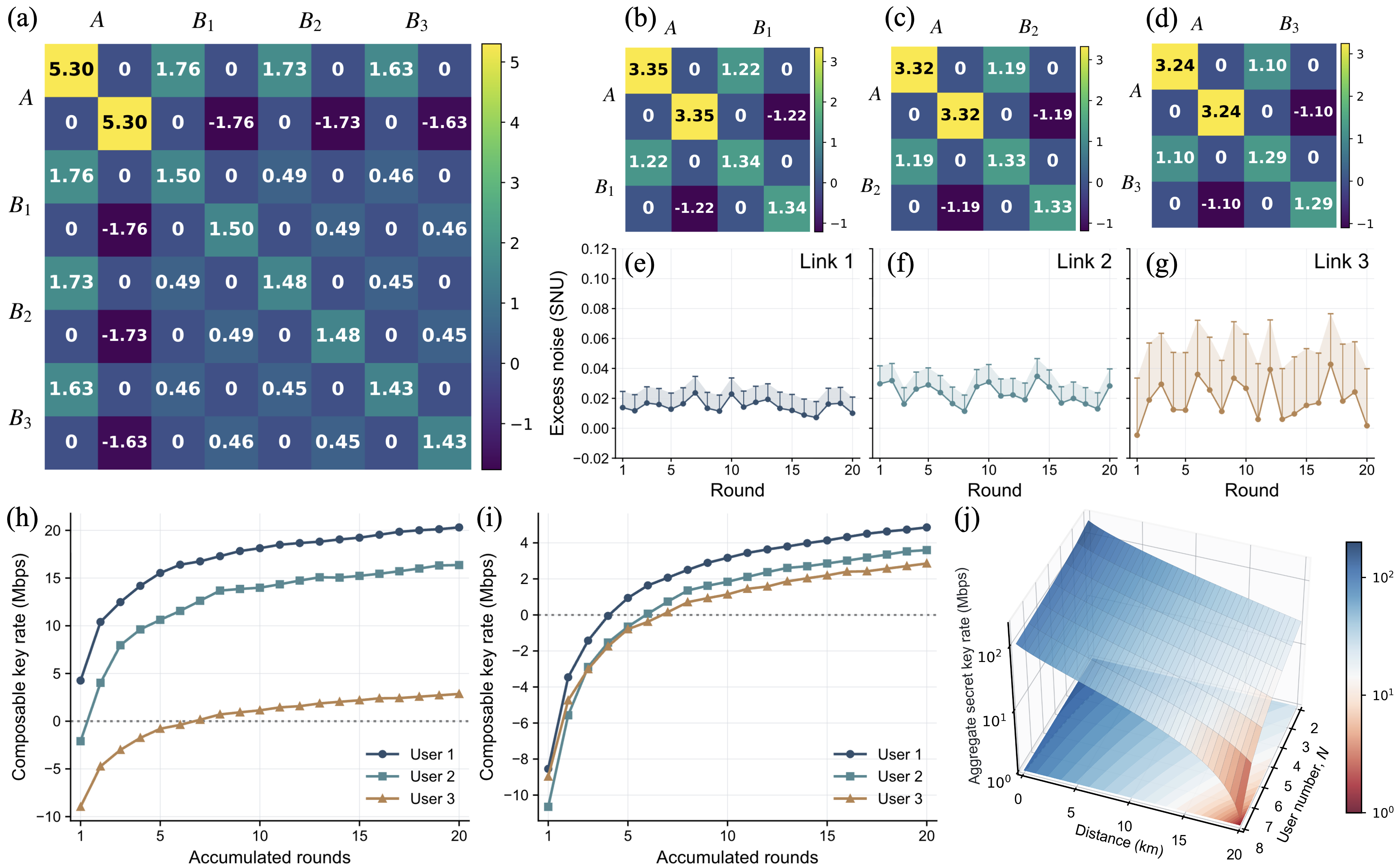}
    \caption{\textbf{Experimental results.} (a) Covariance matrix $\gamma_{AB_1B_2B_3}$ obtained after accumulating data over 20 rounds. (b)--(d) Conditional covariance matrices $\gamma_{AB_1}^{Y_2Y_3}$, $\gamma_{AB_2}^{Y_1Y_3}$, and $\gamma_{AB_3}^{Y_1Y_2}$, respectively. (e)--(g) Input-referred excess noise of each optical link, evaluated separately in every round from the corresponding unconditioned, pre-detector $A$--$B_i$ covariance block and averaging over the $x$ and $p$ quadratures. The one-sided error bars show the per-round Gaussian parameter-estimation correction $w\sigma_\epsilon$; the composable key rates are evaluated using the joint residual-Wishart confidence region. (h) Experimental composable key rates as the accumulated number of rounds increases. (i) Projected composable key rates when all three users employ the measured chip-based receiver efficiency. (j) Total composable key rate as a function of distance and user number, where surface height and colour encode the finite-size total network rate for $N=2$--8 chip-based users; the corresponding heat map is projected onto the base plane.}\label{Fig: Results}
\end{figure*}

Figure~\ref{Fig: IdealDetectorAggregate} quantifies the finite-size cost of extending composable security to a multi-user network. The gap between the composable and asymptotic total rates widens with both $N$ and distance, reflecting the weaker conditional Alice--Bob correlations after passive splitting and the growing relative weight of statistical and composable corrections. Remarkably, the two rates remain close in the practically relevant access regime: at 20~km, the composable total key rates retain approximately 93\% and 86\% of their asymptotic values for $N=2$ and $N=4$, respectively. Previous asymptotic analysis established that the total key rate of this multi-user protocol approaches the one-way network key-rate limit under practical operating conditions~\cite{bian2026approaching}. Together, these results extend near-limit multi-user key generation beyond the asymptotic regime to finite-size composable security.

\par\medskip
\noindent\textbf{Experimental network performance}\par\nobreak\smallskip
\noindent 
In the 4-node CV-QAN as shown in Fig.~\ref{Fig: Exp}(a), the server prepares Gaussian-modulated coherent states at 1~GBaud and polarization-multiplexes the quantum and reference signals before transmission through a 10-km feeder fiber. A passive splitter broadcasts the same waveform to three users with losses of approximately 6, 6 and 3~dB, respectively. All three links operate concurrently without allocating separate frequency bands or time slots to individual users. The digital-signal-processing routines are summarized in Fig.~\ref{Fig: Exp}(a). The transmitter combines the quantum data with QPSK training symbols and a Zadoff--Chu synchronization sequence. Receiver processing performs synchronization, filtering and phase-noise compensation to recover the quadrature data.

Each user employs an independent local oscillator and a polarization-diversity coherent receiver. Users 1 and 2 use discrete-component receivers, whereas User 3 uses two shot-noise-limited homodyne detectors and balance-control modules integrated on a 220-nm silicon-on-insulator platform (Fig.~\ref{Fig: Exp}(b-d)). The $3\times0.75~\mathrm{mm}^{2}$ chip provides the quadrature measurements required by the protocol while replacing much of the bulk optical front end. After receiver DSP and shot-noise normalization, the synchronized data yield the global covariance matrix $\widehat{\gamma}_{AB_1B_2B_3}$. For each link, conditioning on virtual heterodyne measurements of the other users produces the two-mode covariance matrix used to evaluate composable finite-size key rates within the joint confidence region. We analysed 20 rounds of $2.56\times10^{8}$ symbols and accumulated them to a maximum block length of $5.12\times10^{9}$ symbols to determine how the composable key rates evolve with increasing data size.

\begin{table*}[t]
\caption{
Comparison of representative downstream broadcast CV-QKD
access networks. 
}
\label{tab:downstream_comparison}

\begingroup
\small
\renewcommand{\arraystretch}{1.3}
\setlength{\tabcolsep}{6pt}

\begin{ruledtabular}
\begin{tabular}{lcclcc}
Work
& \shortstack{Users}
& \shortstack{User integration}
& Security
&  \shortstack{Key rate per user (Mbps)}
& \shortstack{Distance (km)} \\
\hline

Hajomer et al.~\cite{hajomer2024continuous2}
& 8
& No
& Finite-size PE
& 0.125
& 11 \\

Pan et al.~\cite{pan2025high}
& 16
& No
& Asymptotic
& 2.086
& 6 \\

Bian et al.~\cite{bian2026approaching}
& 2
& No
& Asymptotic
& 2.225
& 30 \\

R. Zhang et al.~\cite{zhang2026adaptable}
& 4
& No
& Finite-size
& 6.044
& 11 \\

\textbf{This work}
& \textbf{3}
& \textbf{Yes (1/3 users)}
& \textbf{Composable finite-size}
& \textbf{13.176}
& \textbf{10} \\

\end{tabular}
\end{ruledtabular}

\endgroup
\end{table*}

The complete data set gives the multimode covariance matrix in Fig.~\ref{Fig: Results}(a), including the inter-user correlations produced by measurements of the shared optical mode. These correlations represent side information available to non-target users. The Schur-complement reduction yields the three conditional Alice--Bob covariance matrices in Figs.~\ref{Fig: Results}(b)--\ref{Fig: Results}(d), which enter the finite-size analysis for the three links. The input-referred excess noise is evaluated separately for each acquisition round from the unconditioned, pre-detector $A$--$B_i$ covariance block, with its covariance parameters averaged over the $x$ and $p$ quadratures (Figs.~\ref{Fig: Results}(e)--\ref{Fig: Results}(g)). 

Figure~\ref{Fig: Results}(h) shows how the composable key rates evolve as the accumulated block length increases. Statistical uncertainty initially prevents the weakest link from producing a positive key, while larger data blocks narrow the confidence regions and allow the rates to stabilize. At $5.12\times10^{9}$ symbols, Users 1, 2 and 3 achieve composable key rates of 20.31, 16.36 and 2.86~Mbps, respectively, yielding a total rate of 39.53~Mbps. These simultaneous keys are generated from shared optical pulses without user-specific wavelength or frequency channels.
To assess the performance when all three users employ chip-based receivers, we use the measured global covariance matrix $\widehat{\gamma}_{AB_1B_2B_3}$ to characterize the experimental channel conditions. Keeping these inferred conditions fixed, we assign the measured silicon-receiver efficiency to each user and recalculate the conditional covariance matrices and composable key rates. This experiment-constrained projection isolates the effect of receiver efficiency from channel variations. As shown in Fig.~\ref{Fig: Results}(i), all three links become positive from the seventh accumulated round and reach 4.86, 3.60 and 2.86~Mbps at the largest block size, yielding a total rate of 11.31~Mbps. The comparison with Fig.~\ref{Fig: Results}(h) quantifies the rate penalty associated with the present chip-receiver efficiency while predicting positive composable key rates for all three chip-based users.

Figure~\ref{Fig: Results}(j) further explores scalability through a numerical sweep of transmission distance and user number for $N=2$--8 chip-based users. This calculation uses the measured chip-receiver efficiency, a block length of $7.5\times10^{9}$ symbols, and zero additional detector noise. The total composable key rate decreases with increasing distance and user number, reflecting the combined effects of transmission loss, passive splitting, and finite-size corrections. Nevertheless, positive rates persist throughout the evaluated range up to 20~km and eight users; for eight users at 20~km, the total rate is approximately 1.26~Mbps. The results indicate that simultaneous composable key generation can extend beyond the demonstrated three-user network to larger numbers of chip-based users.

\par\medskip
\noindent\textbf{Discussion}\par\nobreak\smallskip
\noindent
In this work, we promote the composable CV-QAN from a collection of point-to-point links sharing hardware to a genuinely multi-user cryptographic primitive. The proposed framework enables independent composable keys to be generated concurrently without user-specific wavelength, frequency, or time-slot resources. It features the simultaneous realization of concurrent key generation, finite-size composability, and shared-resource operation within a single CV-QAN architecture.

Table~\ref{tab:downstream_comparison} places our results in the context of representative downstream broadcast CV-QKD access networks. Previous experiments have demonstrated concurrent key generation and high network capacity. Our work advances this direction by jointly realizing concurrent key generation, composable finite-size security, and user-side photonic integration in a three-user network sharing a common source. The demonstration includes two discrete-component receivers and one silicon-photonic receiver, with the integrated user achieving a composable key rate of 2.86~Mbps.

Regarding scalability, a coherent-state source and a passive distribution network are shared across all users, leaving the receiver front end as the principal user-specific hardware replicated per branch. Photonic integration of heterodyne detection condenses this bulky receiver front end into a compact user terminal, significantly reducing the per-user hardware footprint. On the security-analysis side, conditional reduction keeps the dimension of each final Holevo optimization fixed at two modes. In combination, these features support scalable hardware deployment and security evaluation.

The present demonstration also identifies priorities for future optimization. Extending the framework to broader attack models, reducing chip insertion loss and receiver noise, and integrating optical control, parameter estimation, and privacy amplification into real-time operation will be important under field drift and heterogeneous user conditions. These advances would turn simultaneous composably secure access into a deployable ``last-mile'' service whose hardware resources and security guarantee scale together with the network.

\par\medskip
\noindent
\textbf{Acknowledgments.}
This work was supported by the National Natural Science Foundation of China (U24B20135, 62471446 and 62671570), the National Cryptologic Science Fund of China (2025NCSF02050), the Sichuan Science and Technology Program (Grants No. 2026QYTQ0002, 2026NSFSC0391, 2024JDDQ0008, 2025ZYD0152), the Basic Research Program of China (Grant No. 20253.2DZ210-010), the National Key Laboratory of Security Communication Foundation (6142103042504), and the Fundamental Research Funds for the Beijing University of Posts and Telecommunications under Grant 2026TSQY07. 

\par\medskip
\noindent
\textbf{Author contributions.}
Y.B. and Y.P. contributed equally to this work. S.P., B.X. and Y.Z. conceived the idea. Y.B. and S.P. developed the security analysis framework, and Y.B. and J.M. performed the key-rate calculations and numerical simulations. Y.P. led the experimental implementation, together with X.X., D.L., J.Y., H.W., Y.L., W.H., and S.Y., including the setup of the transmitter, receiver, and network channel, as well as the characterization of the photonic chips. Y.B. wrote the original manuscript with input from all authors. S.P., B.X., and Y.Z. jointly supervised and coordinated the project. All authors contributed to the scientific discussions and interpretation of the results. 

\par\medskip
\noindent
\textbf{Data availability.}
The datasets generated and analyzed during the current study are not publicly available due to the extremely large size of the raw data, but are available from the corresponding author upon reasonable request.

\clearpage
\onecolumngrid
\setlength{\emergencystretch}{3em}
\setcounter{secnumdepth}{0}
\setcounter{tocdepth}{1}
\pdfbookmark[0]{Supplementary Information}{supplement}
\begin{center}
{\large\bfseries Supplementary Information\par}
\medskip
{\large A Chip-Based Quantum Access Network with Composable Security\par}
\end{center}

This Supplementary Information provides the derivations supporting the composable security analysis in the main text. Sections S1–S4 describe the protocol and security model, characterize the state conditioned on successful reconciliation, and derive the composable key-rate bound. Section S5 presents the conditional Gaussian states and the Holevo information calculation with trusted detection. Section S6 establishes the Wishart distribution of the fitted residual scatter used in finite-size parameter estimation.

\begingroup
\makeatletter
\let\l@subsection\@gobbletwo
\let\l@subsubsection\@gobbletwo
\makeatother
\tableofcontents
\endgroup

\section{S1. Protocol, registers and security model}\label{s1.-protocol-registers-and-security-model}

\subsection*{S1.1. Network and measurement model}\label{s1.1.-network-and-measurement-model}

Alice distributes Gaussian-modulated coherent states through a passive optical network to \(N\) users. The security calculation uses an equivalent entanglement-based description in which Alice retains mode \(A\) of a two-mode squeezed state and sends the other mode through the broadcast channel. The output modes are \(B_1,\allowbreak \ldots,\allowbreak B_N\), and Eve holds a quantum system \(E\). Each user performs heterodyne detection. The continuous, two-quadrature results are \(Y_i=(Y_{i,\allowbreak x},\allowbreak Y_{i,\allowbreak p})\), and \(\mathbf Y_{-i}\) denotes the results of all users other than the target user \(i\). Let \(X\) denote Alice\textquotesingle s continuous modulation variable or its rescaled equivalent heterodyne outcome.

After heterodyne detection and digitization, the state for one retained signal takes the classical--quantum form

\[
\rho_{AB_1\cdots B_NE}
=
\sum_{x,\mathbf y}p(x,\mathbf y)
|x\rangle\langle x|_{A}
\otimes \Bigl[ {\textstyle\bigotimes\nolimits_{j=1}^{N}} |y_j\rangle\langle y_j|_{B_j} \Bigr]
\otimes\rho_E^{x,\mathbf y},
\qquad
\mathbf y=(y_1,\ldots,y_N).
\tag{S1}
\]
Here, \(x\) and \(y_i\) are the digitized values of \(X\) and \(Y_i\), stored in classical registers \(A\) and \(B_i\), while \(E\) remains quantum. Under the collective-attack model with independent and identically distributed signals, the \(n\)-signal state before reconciliation is \(\rho^{\otimes n}\). The quadrature convention is \([\hat x,\allowbreak \hat p]=2i\), so the vacuum covariance is \(I_2\). For \(r\) modes, the symplectic form and physicality condition are

\[
\Omega_r=\bigoplus_{j=1}^{r}
\begin{pmatrix}0&1\\-1&0\end{pmatrix},
\qquad
\gamma+i\Omega_r\succeq0.
\tag{S2}
\]

\subsection*{S1.2. Classical processing and block accounting}\label{s1.2.-classical-processing-and-block-accounting}

Reverse reconciliation is performed separately for each target link. Bob \(i\) sends a syndrome to Alice, who uses it and her local data to reconstruct Bob \(i\)\textquotesingle s digitized string. A verification hash determines whether that link proceeds. On acceptance, Alice and Bob \(i\) apply the same publicly selected two-universal privacy-amplification hash to obtain the final secret key.

We denote by \(n'\) the total block length and by \(n\) the number of symbols used for key extraction. In the numerical evaluation, we set \(n=n'\) for the Gaussian-modulated data symbols. The training overhead is accounted for separately when converting the per-symbol key rate to Mbps.

The notation used throughout is summarized below.

\par\medskip
{\small
\newcommand{\notationrow}[2]{%
  \noindent\parbox[t]{0.17\linewidth}{\raggedright\strut #1\strut}%
  \hfill\parbox[t]{0.81\linewidth}{\raggedright\strut #2\strut}\par}
\hrule height 0.8pt
\vskip 3pt
\notationrow{\textbf{Symbol}}{\textbf{Meaning}}
\vskip 3pt
\hrule
\vskip 3pt
\notationrow{\(N\)}{Number of users (Bobs); \(N=3\) in the experimental network}
\notationrow{\(n'\)}{Total block length}
\notationrow{\(n\)}{Number of symbols used for key extraction}
\notationrow{\(d_i\)}{Size of the digitized raw-key alphabet for one symbol on link \(i\); \(d_i=d\) when all links use the same alphabet}
\notationrow{\(p_{\mathrm{ec}}^i\)}{Probability of successful reconciliation and verification on link \(i\)}
\notationrow{\(\operatorname{leak}_{\mathrm{ec},\allowbreak i}\)}{Upper bound on reconciliation leakage in bits, excluding the verification tag}
\notationrow{\(\beta_i\)}{Reconciliation efficiency on link \(i\)}
\notationrow{\(\epsilon_{\mathrm s,\allowbreak i}\)}{Smoothing parameter for link \(i\)}
\notationrow{\(\epsilon_{\mathrm h,\allowbreak i}\)}{Privacy-amplification error budget for link \(i\)}
\notationrow{\(\epsilon_{\mathrm{cor},\allowbreak i}\)}{Correctness error bound for link \(i\)}
\notationrow{\(\epsilon_{\mathrm{sec},\allowbreak i}\)}{Secrecy error bound for link \(i\)}
\notationrow{\(\epsilon_{\mathrm{pe},\allowbreak i}\)}{Failure probability of the joint parameter-estimation confidence region for link \(i\)}
\vskip 3pt
\hrule height 0.8pt
}\par\medskip

The numerical evaluation uses an alphabet size of \(d=2^{20}\) for each heterodyne symbol, comprising two quadratures.

\section{S2. Composable security, public communication and successful reconciliation}\label{s2.-composable-security-public-communication-and-successful-reconciliation}

\subsection*{S2.1. Correctness and secrecy with abort}\label{s2.1.-correctness-and-secrecy-with-abort}

Let \(T_i=1\) denote accepted reconciliation and verification on link \(i\), and let \(K_A^i\) and \(K_i\) be the keys held by Alice and Bob \(i\). Aborted links output a designated abort symbol. Correctness requires that the probability of accepting unequal keys is bounded by

\[
\Pr[T_i=1,\ K_A^i\neq K_i]\leq\epsilon_{\mathrm{cor},i}.
\tag{S3}
\]

Alice and Bob verify their reconciled strings using a two-universal hash with a \(v_i\)-bit tag. If the hash seed is chosen independently of both strings, the probability that unequal strings produce the same tag is at most \(2^{-v_i}\). Thus the choice

\[
v_i=\left\lceil\log_2\frac{1}{\epsilon_{\mathrm{cor},i}}\right\rceil
\tag{S4}
\]

\noindent is sufficient. This is a bound on the probability of an undetected error.

For link \(i\), let \(\mathcal E_i\) denote Eve\textquotesingle s quantum information together with the complete measurement records of all non-target users, and let \(C\) denote all public communication. Conditioned on successful reconciliation and verification (\(T_i=1\)), the actual output is the classical--quantum state \(\rho_{K_i\mathcal E_iC\mid T_i=1}\).

In the ideal state, the \(\ell_i\)-bit key is uniformly random and independent of Eve, the non-target users, and the public communication. The side information is unchanged, so the ideal state is \(\tau_{\ell_i}\otimes\rho_{\mathcal E_iC\mid T_i=1}\). Here, \(\tau_{\ell_i}\) represents an ideal \(\ell_i\)-bit key, for which all \(2^{\ell_i}\) possible bit strings are equally likely. Its tensor-product form with \(\rho_{\mathcal E_iC\mid T_i=1}\) expresses that the key is independent of Eve\textquotesingle s information, the non-target users\textquotesingle{} records, and the public communication.

Secrecy bounds the trace distance between the actual and ideal states, weighted by the probability of successful reconciliation and verification:

\[
p_{\mathrm{ec}}^i
D\!\left(
\rho_{K_i\mathcal E_iC\mid T_i=1},
\tau_{\ell_i}\otimes\rho_{\mathcal E_iC\mid T_i=1}
\right)
\leq\epsilon_{\mathrm{sec},i},
\qquad
D(\rho,\omega)=\frac12\|\rho-\omega\|_1.
\tag{S5}
\]

\noindent Thus, \(\epsilon_{\mathrm{sec},\allowbreak i}\) bounds the deviation of the real protocol from an ideal protocol that outputs a uniform, independent key upon success and has the same abort behavior.

\subsection*{S2.2. The state conditioned on successful error correction}\label{s2.2.-the-state-conditioned-on-successful-error-correction}

We now describe the state retained when reconciliation and verification succeed on link \(i\). Let \(\Gamma_i\) denote the set of classical input strings for which the decoder and verification test accept. This set selects the accepted outcomes through the projector

\[
\Pi_{\Gamma_i}
=
\sum_{(x^n,\mathbf y^n)\in\Gamma_i}
|x^n,\mathbf y^n\rangle\langle x^n,\mathbf y^n|
\otimes I_{E^n}.
\tag{S6}
\]

Let \(\mathcal G_i\) denote Alice\textquotesingle s decoding operation, which leaves Bob \(i\)\textquotesingle s raw string and the side information unchanged. After selecting the accepted outcomes and tracing out Alice\textquotesingle s register, we obtain

\[
\sigma_i^n
=
\operatorname{Tr}_{A^n}
\mathcal G_i\!\left(
\Pi_{\Gamma_i}\rho^{\otimes n}\Pi_{\Gamma_i}
\right),
\qquad
\operatorname{Tr}\sigma_i^n=p_{\mathrm{ec}}^i.
\tag{S7}
\]

\noindent Here, \(\sigma_i^n\) retains the probability of successful reconciliation and verification as its weight: its trace is \(p_{\mathrm{ec}}^i\), rather than one. It is therefore a subnormalized state. Dividing by this probability gives the normalized state conditioned on success,

\[
\widetilde\rho_i^n=\frac{\sigma_i^n}{p_{\mathrm{ec}}^i}
\qquad
(p_{\mathrm{ec}}^i>0).
\tag{S8}
\]

\noindent If \(p_{\mathrm{ec}}^i=0\), the link always aborts and no conditional state is defined. In either description, acceptance selects classical outcomes without changing Bob \(i\)\textquotesingle s raw string. The tensor-product reduction in the main text applies to the subnormalized state \(\sigma_i^n\) defined in Eq. (S7).

\subsection*{S2.3. Accounting for public communication}\label{s2.3.-accounting-for-public-communication}

The adversary\textquotesingle s side information for link \(i\) includes the complete measurement records of all non-target users. Messages determined entirely by those records and already public seeds therefore reveal no additional information. The leakage from the target link\textquotesingle s reconciliation and verification messages is bounded using the standard smooth min-entropy leakage bound \cite[Eq. (7)]{tomamichel2012tight}. For a classical message register \(C'\) with at most \(2^\lambda\) possible values,

\[
H_{\min}^{\epsilon_{\mathrm s,i}}(B_i^n\mid Q C')_{\omega}
\geq
H_{\min}^{\epsilon_{\mathrm s,i}}(B_i^n\mid Q)_{\sigma}
-\lambda,
\qquad
\sigma=\operatorname{Tr}_{C'}\omega.
\tag{S9}
\]

\noindent Here, \(Q\) denotes the side information already retained, and \(\sigma\) is the marginal state before \(C'\) is included. Applying this bound gives the total leakage allowance

\[
\lambda_i
=
\operatorname{leak}_{\mathrm{ec},i}
+
v_i,
\tag{S10}
\]

\noindent where \(v_i\) is the verification-tag length.

\section{S3. Tensor-product reduction after error correction}\label{s3.-tensor-product-reduction-after-error-correction}

\subsection*{S3.1. The states before and after error correction}\label{s3.1.-the-states-before-and-after-error-correction}

For target link \(i\), let \(E_i=E\mathbf Y_{-i}\) collect Eve\textquotesingle s quantum information and the measurement records of the other users. Before error correction, the i.i.d. assumption gives \(\rho_{B_i^nE_i^n}=\rho_{B_iE_i}^{\otimes n}\). Keeping Alice\textquotesingle s register gives the extension

\[
\rho_{A^nB_i^nE_i^n}
=\sum_{x,y}|x,y\rangle\langle x,y|_{A^nB_i^n}
\otimes\rho_{E_i^n}^{x,y},
\qquad
\operatorname{Tr}_{A^n}\rho_{A^nB_i^nE_i^n}
=\rho_{B_iE_i}^{\otimes n}.
\tag{S11}
\]

\noindent Here, \(x\) and \(y\) label the complete classical strings in Alice\textquotesingle s and Bob \(i\)\textquotesingle s registers, and the positive operators \(\rho_{E_i^n}^{x,\allowbreak y}\) include their probability weights. Sums over continuous non-target records are understood as integrals.

Using the acceptance set \(\Gamma_i\) defined in Section S2.2, we first select the accepted records and then apply Alice\textquotesingle s decoding operation \(\mathcal G_i\). Tracing out Alice\textquotesingle s register gives

\[
\begin{aligned}
\Pi_{\Gamma_i}
&=\sum_{(x,y)\in\Gamma_i}|x,y\rangle\langle x,y|\otimes I_{E_i^n},\\
\sigma_i^n
&=\operatorname{Tr}_{A^n}\mathcal G_i\!\left(
\Pi_{\Gamma_i}\rho_{A^nB_i^nE_i^n}\Pi_{\Gamma_i}
\right)\\
&=\sum_{(x,y)\in\Gamma_i}|y\rangle\langle y|_{B_i^n}\otimes\rho_{E_i^n}^{x,y}.
\end{aligned}
\tag{S12}
\]

\noindent The last equality follows because Alice\textquotesingle s decoding is a local trace-preserving operation on her register, which is subsequently traced out. It leaves Bob\textquotesingle s raw string and the side information unchanged, so the remaining state contains only the terms indexed by \(\Gamma_i\).

\subsection*{S3.2. Proof of the tensor-product reduction}\label{s3.2.-proof-of-the-tensor-product-reduction}

We prove that the smooth min-entropy of the subnormalized state after error correction is bounded below by that of the initial product state:

\[
H_{\min}^{\epsilon_{\mathrm s,i}}(B_i^n|E_i^n)_{\sigma_i^n}
\ge H_{\min}^{\epsilon_{\mathrm s,i}}(B_i^n|E_i^n)_{\rho_{B_iE_i}^{\otimes n}}.
\tag{S13}
\]

We first state the properties of purified distance and smooth min-entropy used in the proof.

\textbf{Purified distance.} For two generally subnormalized states \(\rho\) and \(\tau\), the purified distance is

\[
P(\rho,\tau)=\sqrt{1-F_G(\rho,\tau)^2},
\qquad
F_G(\rho,\tau)=\|\sqrt\rho\sqrt\tau\|_1
+\sqrt{(1-\operatorname{Tr}\rho)(1-\operatorname{Tr}\tau)}.
\tag{S14}
\]

Given an extension \(\bar\rho\) of \(\rho\), there exists an extension \(\bar\tau\) of \(\tau\) with \(P(\bar\rho,\allowbreak \bar\tau)=P(\rho,\allowbreak \tau)\). Moreover, for a trace-nonincreasing completely positive map \(\mathcal E\),

\[
F_G(\mathcal E(\rho),\mathcal E(\tau))\ge F_G(\rho,\tau),
\qquad
P(\mathcal E(\rho),\mathcal E(\tau))\le P(\rho,\tau).
\tag{S15}
\]

\textbf{Smooth min-entropy.} The \(\epsilon\)-smooth min-entropy is defined by

\[
H_{\min}^{\epsilon}(B_i^n|E_i^n)_\rho
=\max_{\tau\in\mathcal B^\epsilon(\rho)}H_{\min}(B_i^n|E_i^n)_\tau,
\qquad
\mathcal B^\epsilon(\rho)
=\{\tau\succeq0:\operatorname{Tr}\tau\le1,\ P(\tau,\rho)\le\epsilon\}.
\tag{S16}
\]

For a subnormalized state \(\tau\), the min-entropy can be expressed in terms of a quantum channel and a normalized maximally entangled state \(\gamma_i^n\) as

\[
\begin{aligned}
H_{\min}(B_i^n|E_i^n)_\tau
&=-\log_2\!\left[d_i^n\max_{\mathcal E}
\left\langle(\operatorname{id}_{B_i^n}\otimes\mathcal E)(\tau),\gamma_i^n\right\rangle\right]\\
&=-\log_2\!\left[d_i^n\max_{\mathcal E}
F_G^2\!\left((\operatorname{id}_{B_i^n}\otimes\mathcal E)(\tau),\gamma_i^n\right)\right].
\end{aligned}
\tag{S17}
\]

\noindent Here, \(\langle X,\allowbreak Y\rangle=\operatorname{Tr}(X^\dagger Y)\), \(\mathcal E:E_i^n\rightarrow(B_i')^n\) is a CPTP map, and \((B_i')^n\) is a copy of Bob\textquotesingle s register with dimension \(d_i^n\). The maximally entangled state is specified below.

\textbf{Classical smoothing.} Since the reference state is classical on Bob\textquotesingle s and the non-target users\textquotesingle{} measurement registers, a state attaining the smoothed min-entropy can be chosen with the same classical structure. We use this property to construct the nearby state in the proof.

\textbf{Constructing an extended state before error correction.} By the definition of smooth min-entropy, choose \(\tau_i^n\in\mathcal B^\epsilon(\rho_{B_iE_i}^{\otimes n})\) such that

\[
H_{\min}^{\epsilon}(B_i^n|E_i^n)_{\rho_{B_iE_i}^{\otimes n}}
=H_{\min}(B_i^n|E_i^n)_{\tau_i^n}.
\tag{S18}
\]

\noindent By classical smoothing, this state has the CCQ form

\[
\tau_i^n
=\sum_{y,\mathbf z}q(y,\mathbf z)
|y\rangle\langle y|_{B_i^n}
\otimes|\mathbf z\rangle\langle\mathbf z|_{\mathbf Y_{-i}^n}
\otimes\tau_{E^n}^{y,\mathbf z}.
\tag{S19}
\]

\noindent Here, \(y\) and \(\mathbf z\) denote the complete strings of target and non-target outcomes, respectively. As before, sums over continuous records are understood as integrals. For a subnormalized state, the weights \(q\) sum to at most one.

The reference state is extended to include Alice as in Eq. (S11). The extension property of purified distance then gives an extension \(\widetilde\tau_{A^nB_i^nE_i^n}\) of \(\tau_i^n\) satisfying

\[
P\!\left(\rho_{A^nB_i^nE_i^n},\widetilde\tau_{A^nB_i^nE_i^n}\right)
=P\!\left(\rho_{B_iE_i}^{\otimes n},\tau_i^n\right)
\le\epsilon.
\tag{S20}
\]

\textbf{Mapping the extended state to a CCQ form.} Define the measurements in the classical bases of Alice\textquotesingle s, Bob\textquotesingle s, and the non-target users\textquotesingle{} records by

\[
\begin{aligned}
\mathcal M_{AB_i}(\eta)
&=\sum_{x,y}P_{x,y}\eta P_{x,y},
& P_{x,y}&=|x,y\rangle\langle x,y|_{A^nB_i^n}\otimes I_{E_i^n},\\
\mathcal M_{-i}(\eta)
&=\sum_{\mathbf z}P_{\mathbf z}\eta P_{\mathbf z},
& P_{\mathbf z}&=I_{A^nB_i^n}\otimes|\mathbf z\rangle\langle\mathbf z|_{\mathbf Y_{-i}^n}\otimes I_{E^n}.
\end{aligned}
\tag{S21}
\]

\noindent Applying \(\mathcal E_m=\mathcal M_{-i}\circ\mathcal M_{AB_i}\) gives

\[
\widehat\tau=\mathcal E_m(\widetilde\tau)
=\sum_{x,y,\mathbf z}q(x,y,\mathbf z)
|x,y\rangle\langle x,y|_{A^nB_i^n}
\otimes|\mathbf z\rangle\langle\mathbf z|_{\mathbf Y_{-i}^n}
\otimes\tau_{E^n}^{x,y,\mathbf z},
\qquad
\operatorname{Tr}_{A^n}\widehat\tau=\tau_i^n.
\tag{S22}
\]

\noindent These measurements leave the reference state unchanged. Monotonicity of purified distance therefore gives

\[
\begin{aligned}
P(\rho_{A^nB_i^nE_i^n},\widehat\tau)
&=P\!\left(\mathcal E_m(\rho_{A^nB_i^nE_i^n}),\mathcal E_m(\widetilde\tau)\right)\\
&\le P(\rho_{A^nB_i^nE_i^n},\widetilde\tau)\le\epsilon.
\end{aligned}
\tag{S23}
\]

\textbf{The CCQ state after error correction.} Apply the same projection and decoding operation as in Eq. (S12) to the extended state:

\[
\begin{aligned}
\widetilde\sigma_i^n
&=\operatorname{Tr}_{A^n}\mathcal G_i\!\left(\Pi_{\Gamma_i}\widehat\tau\Pi_{\Gamma_i}\right)\\
&=\sum_{\substack{(x,y)\in\Gamma_i\\\mathbf z}}q(x,y,\mathbf z)
|y\rangle\langle y|_{B_i^n}
\otimes|\mathbf z\rangle\langle\mathbf z|_{\mathbf Y_{-i}^n}
\otimes\tau_{E^n}^{x,y,\mathbf z}.
\end{aligned}
\tag{S24}
\]

\noindent Since projection, decoding, and partial trace are trace-nonincreasing completely positive operations,

\[
P(\sigma_i^n,\widetilde\sigma_i^n)
\le P(\rho_{A^nB_i^nE_i^n},\widehat\tau)\le\epsilon.
\tag{S25}
\]

\noindent Thus \(\widetilde\sigma_i^n\in\mathcal B^\epsilon(\sigma_i^n)\) and

\[
H_{\min}^{\epsilon}(B_i^n|E_i^n)_{\sigma_i^n}
\ge H_{\min}(B_i^n|E_i^n)_{\widetilde\sigma_i^n}.
\tag{S26}
\]

\textbf{Comparing the min-entropies using the quantum-channel expression.} Define the normalized maximally entangled state by

\[
|\gamma_i^n\rangle
=\frac1{\sqrt{d_i^n}}\sum_y|y\rangle_{B_i^n}\otimes|y\rangle_{(B_i')^n},
\qquad
\gamma_i^n=|\gamma_i^n\rangle\langle\gamma_i^n|.
\tag{S27}
\]

\noindent Equivalently, with the unnormalized vector \(|\widetilde\gamma_i\rangle=\sum_y|y\rangle_{B_i^n}\otimes|y\rangle_{(B_i')^n}\) and \(\widetilde\gamma_i=|\widetilde\gamma_i\rangle\langle\widetilde\gamma_i|\), we have \(\gamma_i^n=\widetilde\gamma_i/d_i^n\). The min-entropy formula in Eq. (S17) therefore becomes

\[
H_{\min}(B_i^n|E_i^n)_{\tau_i^n}
=-\log_2\max_{\mathcal E}\operatorname{Tr}\!\left[
(\operatorname{id}_{B_i^n}\otimes\mathcal E)(\tau_i^n)\widetilde\gamma_i\right].
\tag{S28}
\]

\noindent For each CPTP map \(\mathcal E:E_i^n\rightarrow(B_i')^n\), the CCQ expansion gives

\[
\begin{aligned}
&\operatorname{Tr}\!\left[(\operatorname{id}_{B_i^n}\otimes\mathcal E)(\tau_i^n)\widetilde\gamma_i\right]\\
&\quad=\sum_{x,y,\mathbf z}q(x,y,\mathbf z)
\langle y|\mathcal E\!\left(|\mathbf z\rangle\langle\mathbf z|\otimes\tau_{E^n}^{x,y,\mathbf z}\right)|y\rangle\\
&\quad\ge\sum_{\substack{(x,y)\in\Gamma_i\\\mathbf z}}q(x,y,\mathbf z)
\langle y|\mathcal E\!\left(|\mathbf z\rangle\langle\mathbf z|\otimes\tau_{E^n}^{x,y,\mathbf z}\right)|y\rangle\\
&\quad=\operatorname{Tr}\!\left[(\operatorname{id}_{B_i^n}\otimes\mathcal E)(\widetilde\sigma_i^n)\widetilde\gamma_i\right].
\end{aligned}
\tag{S29}
\]

\noindent The inequality follows because the accepted records form a subset of the summation and every term is nonnegative. Maximizing over the same channels and taking \(-\log_2\) yields

\[
H_{\min}(B_i^n|E_i^n)_{\widetilde\sigma_i^n}
\ge H_{\min}(B_i^n|E_i^n)_{\tau_i^n}.
\tag{S30}
\]

\noindent Combining the smoothing bound, the entropy comparison, and the choice of \(\tau_i^n\), we obtain

\[
\begin{aligned}
H_{\min}^{\epsilon}(B_i^n|E_i^n)_{\sigma_i^n}
&\ge H_{\min}(B_i^n|E_i^n)_{\widetilde\sigma_i^n}\\
&\ge H_{\min}(B_i^n|E_i^n)_{\tau_i^n}\\
&=H_{\min}^{\epsilon}(B_i^n|E_i^n)_{\rho_{B_iE_i}^{\otimes n}}.
\end{aligned}
\tag{S31}
\]

\noindent Taking \(\epsilon=\epsilon_{\mathrm s,\allowbreak i}\) gives the tensor-product reduction used in the main text.

\section{S4. Derivation of the composable key rate}\label{s4.-derivation-of-the-composable-key-rate}

\subsection*{S4.1. Privacy amplification and error-correction leakage}\label{s4.1.-privacy-amplification-and-error-correction-leakage}

For a fixed accepted key length \(\ell_i\), two-universal privacy amplification bounds the distance from the ideal key state defined in Section S2.1 \cite{PirandolaPapanastasiou2024}:

\[
p_{\mathrm{ec}}^iD\!\left(
\bar\omega_{K_iE_i^nCF_i},
\tau_{\ell_i}\otimes\bar\omega_{E_i^nCF_i}
\right)
\le\epsilon_{\mathrm s,i}
+\frac12\sqrt{2^{\ell_i-H_{\min}^{\epsilon_{\mathrm s,i}}(B_i^n|E_i^nC)_{\omega_i}}}.
\tag{S32}
\]

\noindent Here, \(C\) contains the public communication accounted for in Section S2.3, \(F_i\) is the independent public privacy-amplification seed, and \(\omega_i\) is the subnormalized state before privacy amplification, with \(\bar\omega\) denoting the normalized accepted output. Setting \(\epsilon_{\mathrm h,\allowbreak i}=\epsilon_{\mathrm{sec},\allowbreak i}-\epsilon_{\mathrm s,\allowbreak i}>0\), a conservative sufficient choice is

\[
\ell_i\le H_{\min}^{\epsilon_{\mathrm s,i}}(B_i^n|E_i^nC)_{\omega_i}
+2\log_2(\sqrt2\,\epsilon_{\mathrm h,i}).
\tag{S33}
\]

\noindent The hashing term is then at most \(\epsilon_{\mathrm h,\allowbreak i}/\sqrt2\), so the secrecy requirement is satisfied. Using the leakage bound from Section S2.3 and \(v_i=\lceil\log_2(1/\epsilon_{\mathrm{cor},\allowbreak i})\rceil\le\log_2(2/\epsilon_{\mathrm{cor},\allowbreak i})\) gives

\[
\ell_i\le H_{\min}^{\epsilon_{\mathrm s,i}}(B_i^n|E_i^n)_{\sigma_i^n}
-\operatorname{leak}_{\mathrm{ec},i}
+\log_2(\epsilon_{\mathrm h,i}^{\,2}\epsilon_{\mathrm{cor},i}).
\tag{S34}
\]

\noindent This is the conservative key-length prescription used in the main text.

\subsection*{S4.2. Tensor-product reduction and finite-size correction}\label{s4.2.-tensor-product-reduction-and-finite-size-correction}

Applying the tensor-product reduction in Eq. (S31), followed by the asymptotic equipartition property, yields

\[
\begin{aligned}
H_{\min}^{\epsilon_{\mathrm s,i}}(B_i^n|E_i^n)_{\sigma_i^n}
&\ge H_{\min}^{\epsilon_{\mathrm s,i}}(B_i^n|E_i^n)_{\rho_{B_iE_i}^{\otimes n}}\\
&\ge nH(B_i|E_i)_\rho-\sqrt n\,\Delta_{\mathrm{aep},i}.
\end{aligned}
\tag{S35}
\]

\noindent For the raw-key alphabet size \(d_i\), the correction is \cite[Eq. (33)]{PirandolaPapanastasiou2024}

\[
\begin{aligned}
\Delta_{\mathrm{aep},i}
&=4\log_2(\sqrt{d_i}+2)
\sqrt{-\log_2\!\left(1-\sqrt{1-\epsilon_{\mathrm s,i}^{\,2}}\right)}\\
&\le4\log_2(\sqrt{d_i}+2)
\sqrt{\log_2\frac{2}{\epsilon_{\mathrm s,i}^{\,2}}}.
\end{aligned}
\tag{S36}
\]

\noindent The upper bound on the penalty is used in the numerical evaluation with \(d_i=2^{20}\). Substituting the entropy bound into the key-length prescription gives

\[
\ell_i\le nH(B_i|E_i)_\rho
-\operatorname{leak}_{\mathrm{ec},i}
-\sqrt n\,\Delta_{\mathrm{aep},i}
+\log_2(\epsilon_{\mathrm h,i}^{\,2}\epsilon_{\mathrm{cor},i}).
\tag{S37}
\]

\subsection*{S4.3. The composable key rate}\label{s4.3.-the-multi-user-composable-key-rate}

The reconciliation efficiency is defined through

\[
H(y_i)-\frac{\operatorname{leak}_{\mathrm{ec},i}}n
=\beta_i I(X:Y_i).
\tag{S38}
\]

\noindent For \(E_i=E\mathbf Y_{-i}\), the conditional entropy is \(H(B_i|E_i)=H(y_i)-\chi(y_i:E\mathbf Y_{-i})\). Digitization cannot increase the combined side information, so

\[
\begin{aligned}
\chi(y_i:E\mathbf Y_{-i})
&\le\chi(Y_i:E\mathbf Y_{-i})\\
&=I(Y_i:\mathbf Y_{-i})+\chi(Y_i:E|\mathbf Y_{-i}).
\end{aligned}
\tag{S39}
\]

\noindent Combining these relations and taking the worst-case conditional Holevo information gives the finite-size rate term

\[
\begin{aligned}
H(B_i|E_i)-\frac{\operatorname{leak}_{\mathrm{ec},i}}n
&\ge R_{\mathrm{wc}}^{AB_i},\\
R_{\mathrm{wc}}^{AB_i}
&=\beta_i I(X:Y_i)
-I(Y_i:\mathbf Y_{-i})
-\chi_{\mathrm{wc}}(Y_i:E|\mathbf Y_{-i}).
\end{aligned}
\tag{S40}
\]

\noindent The conditional Holevo information is evaluated in Section S5. Section S6 provides the statistical basis of the finite-size confidence region used in the main text.

Multiplying the key-length bound by the success probability and dividing by the total block length gives the composable key rate:

\[
R_{\mathrm{LB}}^{AB_i}
=\frac{p_{\mathrm{ec}}^i}{n'}\left[
 nR_{\mathrm{wc}}^{AB_i}-\sqrt n\,\Delta_{\mathrm{aep},i}
 +\log_2(\epsilon_{\mathrm h,i}^{\,2}\epsilon_{\mathrm{cor},i})
\right].
\tag{S41}
\]

\subsection*{S4.4. Link and network security parameters}\label{s4.4.-link-and-network-security-parameters}

Including parameter-estimation failure, the security parameter for link \(i\) is bounded by

\[
\epsilon_i^{\mathrm{key}}
=\epsilon_{\mathrm{cor},i}+\epsilon_{\mathrm{sec},i}+\epsilon_{\mathrm{pe},i}
=\epsilon_{\mathrm{cor},i}+\epsilon_{\mathrm s,i}
+\epsilon_{\mathrm h,i}+\epsilon_{\mathrm{pe},i}.
\tag{S42}
\]

Each link key is required to be secret jointly from Eve, the non-target users\textquotesingle{} records, and the complete public communication. Because the other users\textquotesingle{} final keys are functions of their records and public hashing seeds, they are also covered by this side information. Replacing the keys one at a time by uniform independent keys and applying contractivity and the triangle inequality bounds the network secrecy error by the sum of the per-link secrecy errors. Adding the correctness errors gives the network key-generation bound \(\sum_i\epsilon_i^{\mathrm{key}}\) \cite{portmann2022security}.

For subsequent cryptographic modules with errors \(\epsilon_{i,\allowbreak k}^{\mathrm{mod}}\), composability gives

\[
\epsilon_i^{\mathrm{end}}
\le\epsilon_i^{\mathrm{key}}+\sum_k\epsilon_{i,k}^{\mathrm{mod}},
\qquad
\epsilon_{\mathrm{net}}\le\sum_{i=1}^{N}\epsilon_i^{\mathrm{end}}.
\tag{S43}
\]

\section{S5. Conditional covariance matrices and Gaussian information quantities}\label{s5.-conditional-covariance-matrices-and-gaussian-information-quantities}

\subsection*{S5.1. Conditional covariance matrices}\label{s5.1.-conditional-covariance-matrices}

We use dimensionless quadratures with vacuum variance one. For \(s\) optical modes, the quadrature vector is ordered as \((x_1,\allowbreak p_1,\allowbreak \ldots,\allowbreak x_s,\allowbreak p_s)^T\), and the symplectic form is \(\Omega_s=\bigoplus_{j=1}^{s}\begin{pmatrix}0&1\\-1&0\end{pmatrix}\). A real symmetric covariance matrix \(\gamma\) is physical when \(\gamma+i\Omega_s\succeq0\). With the vacuum variance normalized to unity, the ideal heterodyne outcomes are scaled so that their classical covariance matrix is \cite{GaussianQuantumInformation}

\[
\Sigma_{\mathrm{het}}=\frac{\gamma+I_{2s}}{2}.
\tag{S44}
\]

\noindent This normalization includes both measured quadratures in one symbol.

For target user \(i\), reorder the pre-detection optical modes as \((A,\allowbreak B_i,\allowbreak \mathbf B_{-i})\) and write

\[
\gamma_{AB_i\mathbf B_{-i}}=
\begin{pmatrix}
\gamma_{AB_i}&C_i\\
C_i^T&\gamma_{\mathbf B_{-i}}
\end{pmatrix},
\qquad C_i\in\mathbb R^{4\times2(N-1)}.
\tag{S45}
\]

First consider ideal heterodyne measurements of the non-target optical modes. Denote their outcomes by \(\mathbf V_{-i}\) to distinguish them from the actual receiver records \(\mathbf Y_{-i}\). Gaussian conditioning gives

\[
\gamma_i^c:=\gamma_{AB_i}^{\,\mathbf V_{-i}}
=\gamma_{AB_i}-C_i\bigl(\gamma_{\mathbf B_{-i}}+I_{2(N-1)}\bigr)^{-1}C_i^T.
\tag{S46}
\]

\noindent The conditional covariance is independent of the measurement outcome.

Under the phase-insensitive, quadrature-symmetric model, we parameterize the two-mode covariance matrix as

\[
\gamma(a,b,c)=
\begin{pmatrix}
aI_2&c\sigma_z\\
c\sigma_z&bI_2
\end{pmatrix},
\qquad \sigma_z=\operatorname{diag}(1,-1).
\tag{S47}
\]

\subsection*{S5.2. Receiver model for key-rate evaluation}\label{s5.2.-receiver-model-for-key-rate-evaluation}

We model each receiver by its calibrated detection efficiency \(\eta_j\) and electronic noise \(v_{\mathrm{el},\allowbreak j}\). Receiver noise is assumed to be Gaussian and independent of the incoming state and the other receivers. The trusted-receiver model extends the optical covariance matrix to include the detector environment modes, which remain inaccessible to Eve. The following transformation describes only its reduced action on the detected mode; the full extended covariance matrix is used to evaluate the conditional Holevo information in Section S5.3. The reduced optical covariance and cross-covariance transform as

\[
\gamma_{B_j'}=\eta_j\gamma_{B_j}+\bigl(1-\eta_j+2v_{\mathrm{el},j}\bigr)I_2,
\qquad C_{RB_j'}=\sqrt{\eta_j}\,C_{RB_j}.
\tag{S48}
\]

\noindent where \(R\) denotes any other system. With the normalization of Eq. (S44), this measurement is equivalent to ideal heterodyne detection followed by the classical Gaussian channel

\[
Y_j=\sqrt{\eta_j}\,V_j+\xi_j,
\qquad
\xi_j\sim\mathcal N_2\!\left(0,\bigl(1-\eta_j+v_{\mathrm{el},j}\bigr)I_2\right).
\tag{S49}
\]

\noindent Here, \(V_j\) is the ideal heterodyne outcome before detection and \(Y_j\) is the actual receiver outcome.

This receiver model is also used to evaluate the experimental key rates. For each target link, the target user\textquotesingle s receiver is represented by the extended covariance matrix, including its calibrated detection efficiency, electronic noise, and trusted environment modes, as detailed in Section S5.3. The non-target users are conditioned on their ideal heterodyne outcomes \(\mathbf V_{-i}\) before detection. Both \(I(Y_i:\mathbf V_{-i})\) and \(\chi(Y_i:E\mid\mathbf V_{-i})\) are evaluated using these conditioning records.

This treatment is conservative: the actual non-target records \(\mathbf Y_{-i}\) are obtained from \(\mathbf V_{-i}\) through the local Gaussian channels above. Holding the target outcome \(Y_i\) fixed, data processing therefore gives

\[
I(Y_i:\mathbf Y_{-i})+\chi(Y_i:E\mid\mathbf Y_{-i})
\le I(Y_i:\mathbf V_{-i})+\chi(Y_i:E\mid\mathbf V_{-i}).
\tag{S50}
\]

\noindent Thus, using the ideal non-target records does not underestimate the combined side information available to Eve and the other users.

\subsection*{S5.3. Conditional Holevo information with trusted detection}\label{s5.3.-gaussian-entropy-and-the-target-detector-dilation}

Conditioning on the ideal non-target outcomes \(\mathbf V_{-i}\) gives the two-mode covariance \(\gamma_i^c\) in Eq. (S46). Only the target receiver is extended below. For an \(s\)-mode Gaussian covariance \(\gamma\) with symplectic eigenvalues \(\lambda_k\ge1\), the entropy in bits is

\[
S(\gamma)=\sum_{k=1}^{s}g\!\left(\frac{\lambda_k-1}{2}\right),
\qquad
g(x)=(x+1)\log_2(x+1)-x\log_2x,
\quad g(0)=0.
\tag{S51}
\]

\noindent For the standard-form covariance in Eq. (S47),

\[
\lambda_{\pm}^2=\frac{\Delta\pm\sqrt{\Delta^2-4\det\gamma}}{2},
\qquad
\Delta=a^2+b^2-2c^2,
\qquad
\det\gamma=(ab-c^2)^2.
\tag{S52}
\]

For ideal target heterodyne detection, Alice's conditional covariance is

\[
\gamma_{A\mid Y_i,\mathbf V_{-i}}
=\gamma_A^c-C_{AB_i}^c(\gamma_{B_i}^c+I_2)^{-1}(C_{AB_i}^c)^T.
\tag{S53}
\]

\noindent Assigning the purification of the conditional optical state to Eve gives

\[
\chi(Y_i:E\mid\mathbf V_{-i})
=S(\gamma_i^c)-S(\gamma_{A\mid Y_i,\mathbf V_{-i}}).
\tag{S54}
\]

To include trusted target loss and electronic noise, mix \(B_i\) with mode \(F_0\) of a pure two-mode environment \(F_0G\), where

\[
\gamma_{F_0G}=\begin{pmatrix}
w_iI_2&\sqrt{w_i^2-1}\,\sigma_z\\
\sqrt{w_i^2-1}\,\sigma_z&w_iI_2
\end{pmatrix},
\qquad
w_i=1+\frac{2v_{\mathrm{el},i}}{1-\eta_i},
\quad 0<\eta_i<1.
\tag{S55}
\]

\noindent Let \(S_{\eta_i}\) mix \(B_i,F_0\) on a beam splitter of transmittance \(\eta_i\), leaving \(A,G\) unchanged. The output covariance is

\[
\widetilde\gamma_{AB_i'FG}
=S_{\eta_i}\bigl(\gamma_i^c\oplus\gamma_{F_0G}\bigr)S_{\eta_i}^T.
\tag{S56}
\]

\noindent The environment modes \(F,G\) remain inaccessible to Eve. In the ordering \((AFG,B_i')\), write Eq. (S56) as \(\begin{pmatrix}D&K\\K^T&B'\end{pmatrix}\). Heterodyne conditioning gives

\[
\gamma_{AFG\mid Y_i,\mathbf V_{-i}}=D-K(B'+I_2)^{-1}K^T.
\tag{S57}
\]

\noindent Purity of the enlarged state before and after the target measurement then yields

\[
\chi(Y_i:E\mid\mathbf V_{-i})
=S(\gamma_i^c)-S(\gamma_{AFG\mid Y_i,\mathbf V_{-i}}).
\tag{S58}
\]

\section{S6. Fitted residuals and the Wishart distribution}\label{s6.-conditional-covariance-estimation-and-the-joint-confidence-region}

This section establishes the residual-scatter distribution used in the main text. Let \(U_k\in\mathbb R^4\) contain Alice's and the target user's ideal heterodyne outcomes, and let \(Z_k\in\mathbb R^r\), \(r=2(N-1)\), contain the non-target outcomes defined in Section S5. Assume that the joint vectors are independent and identically distributed Gaussian variables with known zero means. Gaussian regression gives \(U_k=L_iZ_k+R_{i,k}\), where \(L_i=\Sigma_{UZ}\Sigma_Z^{-1}\), and the residuals are independent of \(Z_k\) with covariance \(\Sigma_i^c=(\gamma_i^c+I_4)/2\).

Stack the observations into matrices \(\mathsf U\) and \(\mathsf Z\), and assume \(\operatorname{rank}\mathsf Z=r\). Fitting the regression on the same samples gives
\[
\begin{aligned}
M_Z&=I_n-\mathsf Z(\mathsf Z^T\mathsf Z)^{-1}\mathsf Z^T,\\
\widehat{\mathsf R}_i&=M_Z\mathsf U=M_Z\mathsf R_i,\qquad
S_{R,i}=\mathsf R_i^TM_Z\mathsf R_i.
\end{aligned}
\tag{S59}
\]

\textbf{Proposition S1.} Under these assumptions,
\[
S_{R,i}\mid\mathsf Z\sim\mathcal W_4(\Sigma_i^c,\nu),
\qquad \nu=n-r=n-2(N-1).
\tag{S60}
\]

\noindent Here \(\mathcal W_4(\Sigma_i^c,\nu)\) denotes the four-dimensional Wishart distribution with scale matrix \(\Sigma_i^c\) and \(\nu\) degrees of freedom, so that \(\mathbb E[S_{R,i}\mid\mathsf Z]=\nu\Sigma_i^c\).

\textbf{Proof.} The residual matrix \(\mathsf R_i\) is independent of \(\mathsf Z\) and has independent Gaussian rows with covariance \(\Sigma_i^c\). Conditional on \(\mathsf Z\), the matrix \(M_Z\) is an orthogonal projector of rank \(\nu\), so it can be diagonalized as \(O\operatorname{diag}(I_\nu,0_r)O^T\). Orthogonal invariance implies that \(O^T\mathsf R_i\) has the same row distribution as \(\mathsf R_i\). Hence \(S_{R,i}\) is a sum of \(\nu\) independent Gaussian outer products, which defines the Wishart distribution \cite{Muirhead1982}. \(\square\)

For joint second moments normalized by \(1/n\), the sample Schur complement and the unbiased residual-covariance estimator are
\[
\widehat\Sigma_i^c
=\widehat\Sigma_U-\widehat\Sigma_{UZ}\widehat\Sigma_Z^{-1}\widehat\Sigma_{ZU}
=\frac{S_{R,i}}{n},
\qquad
\widetilde\Sigma_i^c=\frac{S_{R,i}}{\nu}
=\frac{n}{\nu}\widehat\Sigma_i^c.
\tag{S61}
\]
If sample means are subtracted, an intercept is fitted and \(\nu=n-r-1\), assuming the augmented design has full rank. For covariances normalized by \(1/(n-1)\), the correction factor in Eq. (S61) is then \((n-1)/\nu\).

Whitening Eq. (S60) gives a standard Wishart matrix. Applying the Gaussian singular-value bound \cite{DavidsonSzarek2001} yields the joint matrix confidence interval stated in the main text, with \(\sqrt\nu>2+\sqrt{2\ln(2/\epsilon_{\mathrm{pe},i})}\). Restricting this interval to physical standard-form covariances assumes that the true conditional covariance belongs to the family in Eq. (S47).

\clearpage
\twocolumngrid
\bibliography{refs}
\end{document}